\documentclass[letterpaper]{article} 
\usepackage{aaai2027}  
\usepackage[hyphens]{url}  
\usepackage{graphicx} 
\usepackage{natbib}  
\usepackage{caption} 
\usepackage{newfloat}
\usepackage{listings}
\DeclareCaptionStyle{ruled}{labelfont=normalfont,labelsep=colon,strut=off} 
\DeclareFloatingEnvironment[fileext=lst,name=Listing,placement=tb]{listing}

\usepackage{booktabs}
\usepackage{adjustbox}
\usepackage{amsmath}
\usepackage{xcolor}
\usepackage{pgfplots}
\pgfplotsset{compat=1.17}
\usetikzlibrary{arrows.meta,positioning,calc,fit}
\definecolor{steel}{HTML}{6594B1}
\definecolor{navy}{HTML}{213C51}
\definecolor{accent}{HTML}{FF7444}

\newcommand{\para}[1]{\par\smallskip\noindent\textbf{#1}\hspace{0.4em}}

\definecolor{findbg}{HTML}{F1ECF7}
\newcommand{\findings}[1]{\par\medskip\noindent\fcolorbox{black!65}{findbg}{%
  \parbox{\dimexpr\columnwidth-2\fboxsep-2\fboxrule\relax}{\small
  \textbf{Findings.}\enspace #1}}\par\medskip}
\newcommand{\analysisN}{443}
\newcommand{\harvestsize}{579}
\newcommand{\corpussize}{574}

\title{Are They Really Multi-Agent?\\Architectures, Claims, and Containers in LangGraph Systems}
\author{
    Meriem Mastouri\textsuperscript{\rm 1},
    Emna Ksontini\textsuperscript{\rm 1},
    Amine Barrak\textsuperscript{\rm 2}
}
\affiliations{
    \textsuperscript{\rm 1}University of North Carolina Wilmington, USA\\
    \textsuperscript{\rm 2}Oakland University, USA\\
    aminebarrak@oakland.edu
}

\begin{document}

\maketitle

\begin{abstract}
Large language model (LLM) agents are increasingly shaping software
frameworks, benchmarks, and deployment platforms. However, the distinction
between workflows and agents remains inconsistent, and little is known
about how multi-agent systems are actually implemented, described, and
deployed.
In this paper, we conduct an empirical study of 443 open-source LangGraph
systems that ship deployment artifacts. We examine their source-level
architectures, compare implemented architectures with repository claims,
and investigate how logical agents map to container deployments.
Our findings reveal substantial gaps between claims and implementations.
We find that 67.3\% of systems are fixed workflows or single-agent
applications, while 40.7\% of systems making architectural claims
overstate their agent multiplicity. Two-thirds of fixed-roster
multi-agent systems hide agents beyond the outer graph, and only three
systems assign an agent role its own container. Moreover, multi-agent
systems are substantially more likely to execute model-generated code,
often without isolation.
These findings help researchers develop more representative benchmarks
and datasets, practitioners assess agent architectures beyond advertised
claims, and tool and platform developers design analysis and deployment
solutions that better reflect real-world agentic systems.
\end{abstract}

\section{Introduction}
\label{sec:intro}

\definecolor{adLLM}{HTML}{DCE8F7}\definecolor{adLLMd}{HTML}{3A6EA5}
\definecolor{adRule}{HTML}{FBEBD0}\definecolor{adRuled}{HTML}{B7883A}
\definecolor{adOk}{HTML}{E1F0DC}\definecolor{adOkd}{HTML}{6E9E63}
\definecolor{adGrey}{HTML}{EEEEEE}\definecolor{adGreyd}{HTML}{8A8A8A}
\begin{figure}[t]
\centering
\begin{tikzpicture}[
  font=\scriptsize\sffamily, >={Stealth[length=3.5pt]},
  adbox/.style={draw, line width=0.6pt, rounded corners=2pt, align=center, minimum height=0.55cm},
  adllm/.style={adbox, fill=adLLM, draw=adLLMd, minimum width=1.5cm, font=\scriptsize\sffamily\bfseries},
  adout/.style={adbox, minimum width=1.25cm, minimum height=0.45cm},
  adlab/.style={font=\tiny\ttfamily, inner sep=1pt},
  adpanel/.style={draw=black!45, line width=0.5pt, rounded corners=3pt},
]
\begin{scope}
\node[adllm] (la) at (0,0) {LLM};
\node[adbox, fill=adRule, draw=adRuled, minimum width=3.2cm, below=0.55cm of la] (ra)
  {\textbf{Developer rule}\\\texttt{score > 0.7}};
\node[adlab, fill=adGrey, right=1pt of $(la.south)!0.5!(ra.north)$] {score=0.82};
\draw[->, line width=0.7pt] (la) -- (ra);
\node[adout, fill=adOk, draw=adOkd, below left=0.45cm and -1.45cm of ra] (aa) {Accept};
\node[adout, fill=adGrey, draw=adGreyd, below right=0.45cm and -1.45cm of ra] (va) {Revise};
\draw[->, line width=0.7pt] (ra.south) ++(-0.05,0) |- ++(0,-0.2) -| (aa.north);
\draw[->, line width=0.5pt, densely dashed, adGreyd] (ra.south) ++(0.05,-0.2) -| (va.north);
\node[below=0.12cm of $(aa.south)!0.5!(va.south)$, font=\scriptsize\sffamily\bfseries, text=adRuled] (ta) {code decides};
\node[anchor=north, font=\tiny\ttfamily, below=0.02cm of ta] (ca) {ok = s.score > 0.7};
\node[adpanel, fit=(la)(ra)(aa)(va)(ca), inner sep=4pt, label={[font=\scriptsize\sffamily\bfseries]above:(a) Workflow}] {};
\end{scope}
\begin{scope}[xshift=4.2cm]
\node[adllm] (lb) at (0,0) {LLM};
\node[adbox, fill=adGrey, draw=adGreyd, minimum width=3.2cm, below=0.55cm of lb] (rb)
  {\textbf{Dispatcher}\\\texttt{return d.next}};
\node[adlab, fill=adLLM, right=1pt of $(lb.south)!0.5!(rb.north)$] {next="accept"};
\draw[->, line width=1.1pt, adLLMd] (lb) -- (rb);
\node[adout, fill=adOk, draw=adOkd, below left=0.45cm and -1.45cm of rb] (ab) {Accept};
\node[adout, fill=adGrey, draw=adGreyd, below right=0.45cm and -1.45cm of rb] (vb) {Revise};
\draw[->, line width=1.1pt, adLLMd] (rb.south) ++(-0.05,0) |- ++(0,-0.2) -| (ab.north);
\draw[->, line width=0.5pt, densely dashed, adGreyd] (rb.south) ++(0.05,-0.2) -| (vb.north);
\node[below=0.12cm of $(ab.south)!0.5!(vb.south)$, font=\scriptsize\sffamily\bfseries, text=adLLMd] (tb) {model decides};
\node[anchor=north, font=\tiny\ttfamily, below=0.02cm of tb] (cb) {return \{"next": d.next\}};
\node[adpanel, fit=(lb)(rb)(ab)(vb)(cb), inner sep=4pt, label={[font=\scriptsize\sffamily\bfseries]above:(b) Agent}] {};
\end{scope}
\end{tikzpicture}
\caption{Code-directed (a, workflow) versus model-directed (b, agent) execution.}
\label{fig:agentdef}
\end{figure}
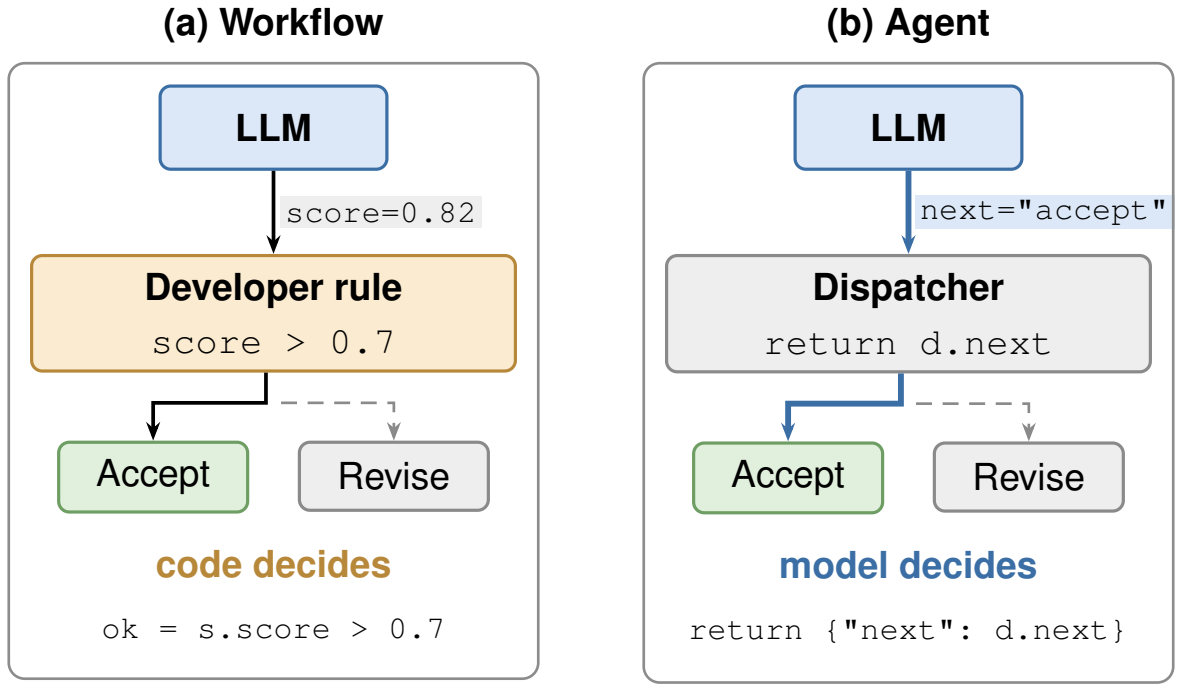

LLM agents are becoming building blocks of software systems, and research
increasingly builds for them: failure taxonomies are derived from
multi-agent traces~\cite{cemri2025mast}, agent operating systems schedule
many agents at once~\cite{mei2025aios}, and agent-to-agent protocols
assume agents deployed as separate services~\cite{a2aspec}. All of this
rests on knowing what an agent is and how agents are implemented,
composed and deployed in practice.

Yet ``agent'' has no agreed meaning. Surveys characterize agents by their
roles, capabilities or internal components~\cite{xi2025rise,guo2024llmma,sumers2024coala},
while Anthropic separates them from workflows by who controls
execution: ``Workflows are systems where LLMs and tools are orchestrated
through predefined code paths,'' whereas agents ``are systems where LLMs
dynamically direct their own processes and tool usage''~\cite{anthropic2024agents}.
Several LLM calls are therefore not necessarily several agents. To identify agents in source code,
we adopt this definition:

\medskip
\noindent\textbf{Definition 1 (Agent).} \textit{An agent is a logically
distinct LLM-driven unit whose output selects the next action the system
executes, rather than providing content that a developer-defined rule
evaluates.}
\medskip

Figure~\ref{fig:agentdef} illustrates the difference. In (a) the LLM
returns a score that a developer's threshold turns into the next step; in
(b) the LLM names the next step and the code dispatches it. Both contain an
LLM and a branch; they differ in which decision is delegated to the
model. The number of LLM calls or prompted roles is thus not
the number of agents.

Identifying agents is only the first step, because a system's
architecture can be read in four places that need not agree: the
\emph{claimed} architecture in its README, the \emph{outer graph} its
framework exposes, the \emph{execution closure} it actually runs,
including agents nested in subgraphs, nodes and tools, and the
\emph{deployment} architecture in its packaging. A ``multi-agent'' README
may describe a pipeline of role-prompted calls, one node may hide several
agents, and several agents may share one container.

These gaps matter for software engineering. Mining studies that sample by
claims may study the wrong architecture; architecture-recovery, testing and
tracing tools that read the outer graph may miss agents; and platforms
that run agents as one unit cannot isolate, scale or restart them
individually. Recent empirical studies have examined the source-level scaffolds of
coding agents~\cite{rombaut2026scaffold}, agent configuration
practices~\cite{galster2026config}, and production agents through
interviews and practitioner surveys~\cite{pan2026measuring}. These
studies provide complementary perspectives on agentic software systems,
while the relationships between their documented architectures, graph
representations, source-level implementations and deployment
configurations remain poorly understood.

We investigate these relationships through an empirical study of 443
open-source LangGraph~\cite{langgraph} systems that ship deployment
artifacts. We characterize agent architectures based on execution
control, examine their composition beyond the outer graph, compare
documented architectural claims against their implementations, and
investigate how logical agent boundaries map to deployment
configurations. This paper makes the following contributions:
\begin{itemize}
\item a source-level characterization of agentic architectures based on
  execution control, distinguishing the outer graph from the execution
  closure;
\item a large-scale empirical investigation of agent composition,
  coordination patterns, and the correspondence between claimed and
  implemented architectures;
\item an empirical analysis of the relationship between agent
  architectures, deployment boundaries, execution capabilities and
  protection mechanisms, with implications for agentic software
  engineering.
\end{itemize}
The dataset, codebooks and analysis scripts are available in our replication package~\cite{replication2026}.

\section{Study Design}
\label{sec:design}

\definecolor{wfcolStep}{HTML}{E9D5F2}
\definecolor{wfcolPool}{HTML}{E6E6E6}
\definecolor{wfcolRQ}{HTML}{D7EBD0}
\colorlet{wfrqline}{steel}
\begin{figure*}[t]
\centering
\begin{tikzpicture}[
  font=\scriptsize\sffamily,
  >={Stealth[length=4pt]},
  wfstep/.style={draw, line width=0.8pt, fill=wfcolStep, align=center, text width=2.3cm,
               minimum height=1.15cm, inner sep=2pt,
               execute at begin node={\hyphenpenalty=10000\exhyphenpenalty=10000}},
  wfsrc/.style={wfstep, fill=white},
  wfana/.style={wfstep, fill=white, dashed},
  wfpool/.style={wfstep, fill=wfcolPool},
  wfrq/.style={wfstep, fill=wfcolRQ, rounded corners=4pt, font=\scriptsize\sffamily\bfseries},
  wfcnt/.style={draw, line width=0.4pt, fill=white, font=\tiny\sffamily\bfseries, inner sep=1.5pt},
  wfflow/.style={->, line width=0.7pt},
  wffeed/.style={->, line width=0.6pt, densely dashed, wfrqline},
]
\def\dx{2.76cm}
\def\dy{2.2cm}
\node[wfstep] (c1) at (0,0) {\textbf{Search GitHub}\\repository + code search\\for LangGraph};
\node[wfstep, right=\dx-2.3cm of c1] (c2) {\textbf{Filter}\\Python, non-fork,\\$>$5 stars, ships\\a deployment file};
\node[wfstep, right=\dx-2.3cm of c2] (c3) {\textbf{Pin commit}\\one commit per\\repository};
\node[wfstep, right=\dx-2.3cm of c3] (c4) {\textbf{Locate graphs}\\and deployment\\artifacts};
\node[wfana,  right=\dx-2.3cm of c4] (c5) {\textbf{Scope check}\\artifact runs a graph\\defined in the repo?};
\node[wfpool, right=\dx-2.3cm of c5] (c6) {\textbf{443 deployed\\LangGraph systems}};
\foreach \a/\b in {c1/c2,c2/c3,c3/c4,c4/c5,c5/c6} \draw[wfflow] (\a) -- (\b);
\node[wfcnt, below=1pt of c2] {579 repositories};
\node[wfcnt, below=1pt of c3] {574 readable};
\node[wfcnt, below=1pt of c5] {$-$72 out of scope, $-$59 collections};
\node[wfsrc, below=\dy-1.15cm of c1] (s1) {\textbf{Source code}\\at the pinned commit};
\node[wfsrc, below=\dy-1.15cm of s1] (r1) {\textbf{README}, name,\\description, topics};
\node[wfsrc, below=\dy-1.15cm of r1] (d1) {\textbf{Deployment files}\\Dockerfile, Compose,\\Kubernetes, Helm};
\node[wfstep, right=\dx-2.3cm of s1] (s2) {\textbf{Outer graph}\\(frame): what tools\\and visualizers see};
\node[wfstep, right=\dx-2.3cm of s2] (s3) {\textbf{Execution closure}\\follow every\\nested subgraph};
\node[wfstep, right=\dx-2.3cm of s3] (s4) {\textbf{Classify}: workflow,\\single, multi-agent,\\runtime roster};
\node[wfstep, right=\dx-2.3cm of s4] (s5) {\textbf{Topology} and\\interaction flags\\(10 shapes + custom)};
\node[wfrq,   right=\dx-2.3cm of s5] (q1) {RQ1: How are\\agent systems\\built?};
\foreach \a/\b in {s1/s2,s2/s3,s3/s4,s4/s5,s5/q1} \draw[wfflow] (\a) -- (\b);
\node[wfcnt, below=1pt of s4] (n4) {two annotators, $\kappa=.74$};
\node[wfstep, right=\dx-2.3cm of r1] (r2) {\textbf{Extract claims}\\system-scoped\\statements only};
\node[wfstep, right=\dx-2.3cm of r2] (r3) {\textbf{Claimed class},\\scope, strength\\(blind to code)};
\node[wfana,  right=\dx-2.3cm of r3, text width=5.1cm] (r4) {\textbf{Compare claimed vs.\ measured class}\\over- and under-claims; Wilson CIs,\\Fisher's exact tests; robustness variants};
\node[wfrq,   anchor=west] (q2) at (q1.west |- r4) {RQ2: Do systems\\describe themselves\\accurately?};
\foreach \a/\b in {r1/r2,r2/r3,r3/r4,r4/q2} \draw[wfflow] (\a) -- (\b);
\node[wfcnt, below=1pt of r3] {validation $\kappa=.97$ ($n=50$)};
\node[wfstep, right=\dx-2.3cm of d1] (d2) {\textbf{Static extractor}\\91 facts per system,\\each with file + line};
\node[wfstep, right=\dx-2.3cm of d2] (d3) {\textbf{Deployment unit}\\graph-to-container\\mapping, replicas};
\node[wfana,  right=\dx-2.3cm of d3, text width=5.1cm] (d4) {\textbf{Relate class to 21 deployment and}\\\textbf{content fields}; permutation tests,\\Holm correction, Cram\'er's $V$};
\node[wfrq,   anchor=west] (q3) at (q1.west |- d4) {RQ3: How are they\\shipped, and what\\do agents change?};
\foreach \a/\b in {d1/d2,d2/d3,d3/d4,d4/q3} \draw[wfflow] (\a) -- (\b);
\node[wfcnt, below=1pt of d3] {replica pass $\kappa=.83$};
\coordinate (bus) at ($(s1.west)+(-0.3,0)$);
\draw[line width=0.7pt] (c6.south) -- ++(0,-0.55) -| (bus |- d1);
\foreach \n in {s1,r1,d1} \draw[wfflow] (bus |- \n) -- (\n.west);
\coordinate (fa) at ($(n4.south)+(-0.5,0)$);
\draw[wffeed] (fa) -- (fa |- r4.north);
\draw[wffeed] ($(n4.south)+(0.5,0)$) -- ++(0,-0.18) -| ($(r4.east)+(0.25,0)$)
            |- ($(d4.north east)+(-1.4,0.22)$) -- ++(0,-0.22);
\foreach \n/\ic in {c1/github, c2/python, c3/code-commit, c4/diagram-project, c5/circle-check, c6/database,
                    s1/code, r1/file-lines, d1/docker, s4/users, s5/diagram-project, d2/gears, d3/cubes,
                    r4/chart-column, d4/chart-column}
  {\coordinate (icp) at ($(\n.north east)+(0.04,0.12)$);
   \fill[white] (icp) circle (0.3);
   \node[inner sep=0] at (icp) {\includegraphics[height=0.44cm]{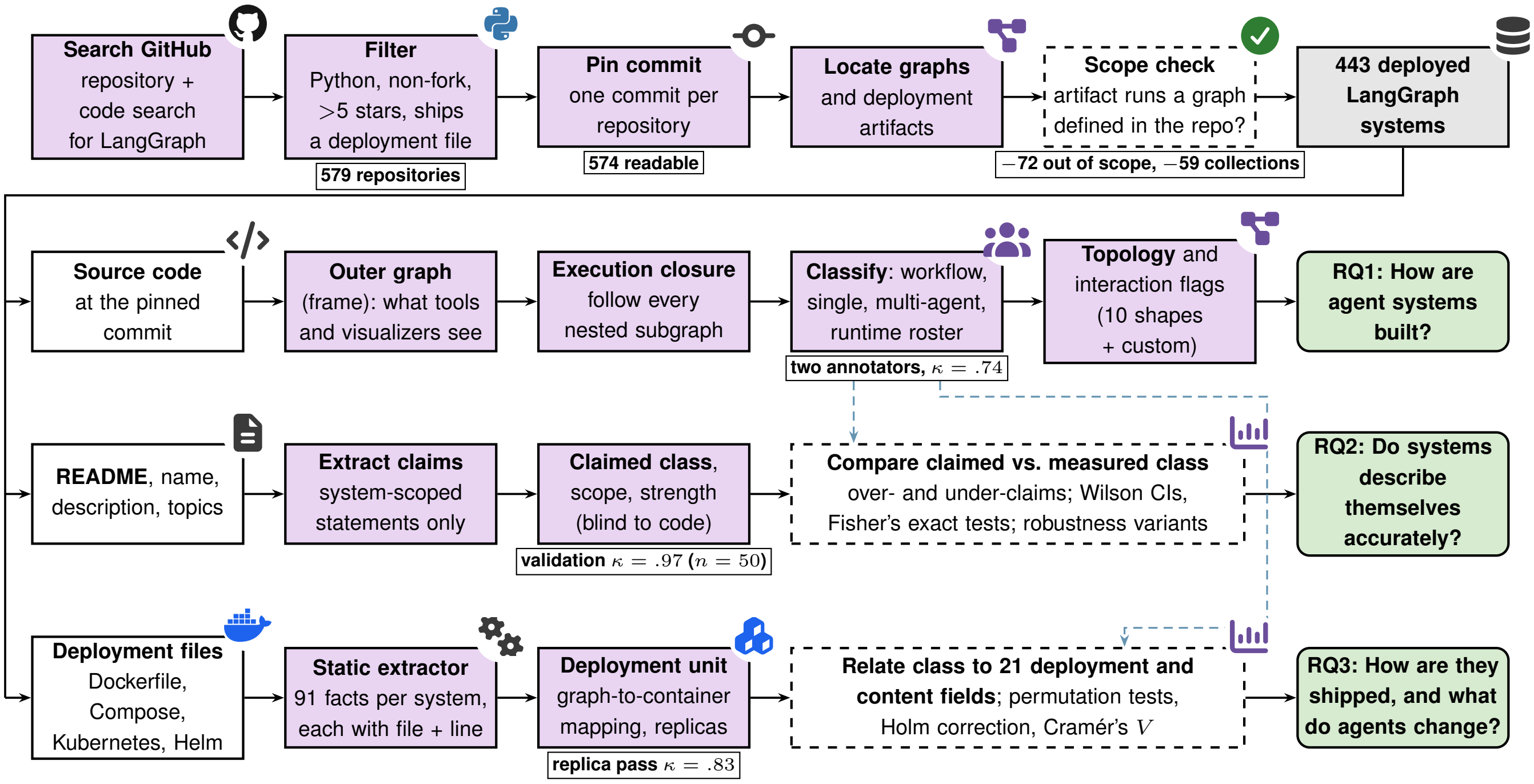}};}
\end{tikzpicture}
\caption{Overview of the study workflow.}
\label{fig:workflow}
\end{figure*}

Figure~\ref{fig:workflow} gives the workflow. Throughout, bracketed ranges are Wilson 95\% intervals; associations are
tested with Fisher's exact or permutation tests, Holm-corrected within
each family, and measured by bias-corrected Cram\'er's $V$, with a
bootstrap interval where we claim no difference.

\para{Corpus.} We harvested GitHub by repository search (name,
description, topics, README) and by code search for LangGraph imports,
bisecting by creation date to get past the 1{,}000-result cap. We kept
non-fork Python repositories with LangGraph evidence, at least six stars,
and a deployment artifact: a Dockerfile, a Compose file, a Kubernetes or
Helm manifest, or a platform descriptor. The star floor is the only
popularity filter. Of the \harvestsize{} repositories harvested, each
pinned to a commit, \corpussize{} had code to read. A repository is in
scope if an artifact it ships containerizes and runs a LangGraph graph
defined in it; 72 (12.5\%) do not, and 59 are \emph{collections} of
unrelated graphs rather than one system. Both groups are excluded, leaving
\analysisN{} systems. Table~\ref{tab:corpus} describes them. Code
measures are taken at the pinned commit (LOC counts non-blank,
non-comment lines); stars, forks and contributors were fetched on
2026-10-08; stack rows are extractor facts. The median system has 38
stars, two contributors and 5.7k lines of Python, and is 2.7 months old
from creation to its pinned commit (commits dated February 2024 to July
2026). The typical system builds one image, runs a three-service Compose
stack and integrates four LLM provider SDKs, almost always including
OpenAI's; these are integrations in the code, not necessarily providers
used in production. Of the systems whose committed lockfiles fix a
LangGraph version, 63\% already use LangGraph 1.x. The corpus is young and mostly small-team, as the
ecosystem is.

\begin{table}[t]
\centering
\small
\setlength{\tabcolsep}{4pt}
\begin{tabular}{@{}lrrrr@{}}
\toprule
 & Q1 & median & Q3 & max \\
\midrule
\multicolumn{5}{@{}l}{\emph{Size and activity}} \\
Stars & 19 & 38 & 110 & 110k \\
Forks & 3 & 8.5 & 28 & 21k \\
Contributors & 1 & 2 & 5 & 237 \\
Commits at the pin & 16 & 54 & 171 & 7,116 \\
Age at the pin (months) & 0.4 & 2.7 & 7.8 & 95 \\
Created in 2025 or 2026 & \multicolumn{4}{r}{84.0\% (368)} \\
Python files & 23 & 51 & 136 & 1,886 \\
Python LOC & 1,874 & 5,736 & 23,221 & 1.1M \\
All source LOC & 2,634 & 7,844 & 28,390 & 1.4M \\
\midrule
\multicolumn{5}{@{}l}{\emph{Stack}} \\
Dockerfiles & 1 & 1 & 2 & 30 \\
Compose services & 2 & 3 & 5 & 28 \\
LLM provider SDKs & 2 & 4 & 5 & 11 \\
Python 3.11/3.12/3.13+ & \multicolumn{4}{r}{43/30/11\%} \\
Uses uv & \multicolumn{4}{r}{45.6\% (202)} \\
Lockfile committed & \multicolumn{4}{r}{47.2\% (209)} \\
OpenAI SDK present & \multicolumn{4}{r}{90.1\% (399)} \\
Vector database & \multicolumn{4}{r}{45.1\% (200)} \\
PostgreSQL / Redis & \multicolumn{4}{r}{37.0 / 37.0\%} \\
LangGraph $\geq$1.0 ($n=195$) & \multicolumn{4}{r}{63.1\% (123)} \\
\midrule
\multicolumn{5}{@{}l}{\emph{Practices}} \\
CI workflow at the pin & \multicolumn{4}{r}{47.7\% (209)} \\
Tests at the pin & \multicolumn{4}{r}{40.0\% (175)} \\
Licence declared & \multicolumn{4}{r}{65.3\% (286)} \\
At least one release & \multicolumn{4}{r}{25.6\% (112)} \\
\bottomrule
\end{tabular}
\caption{Characteristics of the \analysisN{} LangGraph systems.}
\label{tab:corpus}
\end{table}

\para{What counts as an agent.} A LangGraph application is a graph whose
nodes are Python functions, prebuilt agents or nested subgraphs, sharing a
state object~\cite{langgraph}; control moves along static edges,
conditional edges or transfers issued by a node. We apply
Definition~1 to every LLM unit: it is an \emph{agent} if its own output
decides what runs next (Figure~\ref{fig:agentdef}b) and otherwise a
\emph{generator}. Agent roles are counted after de-duplication (a ReAct
loop is one agent, and so are a producer and its critic), and the count
gives the class: a \emph{workflow} has none, a \emph{single-agent} system
one, a \emph{multi-agent} system two or more coordinated by a hub, a
handoff or a shared dispatch, and a \emph{runtime-built roster} creates
its agents (or some of them) at run time. Because agents are often built
inside a node rather than appearing as one, we record class and agent
count twice: over the outer graph (the \emph{frame}), which visualizers
and most static tools read, and over the \emph{execution closure}, the
primary deployed graph with every subgraph and agent that runs within one
invocation. We call a system \emph{divergent} when its class or count differs
between the two.

\para{Codebook.} We built the codebook with a taxonomy-development
method~\cite{nickerson2013taxonomy} from
seven sources that name and define patterns: LangGraph and LangChain
documentation, Anthropic's guidance, Microsoft's orchestration patterns
and a peer-reviewed
survey~\cite{langgraphworkflows,anthropic2024agents,guo2024llmma}; the
replication package lists all seven.
A term was admitted only if its source both names and defines it, and
synonyms were merged by control mechanism rather than by label:
Anthropic's \emph{orchestrator--workers}, LangGraph's \emph{supervisor}
and Guo et al.'s \emph{centralized} structure are one hub pattern.
Topology is the control shape of the primary graph, assigned
most-specific-first from hierarchical, supervisor, orchestrator, network,
reflection, loop, router, parallel and sequential, with \emph{custom} as
the residual. Three flags record handoff between agents, nesting, and a
roster built at run time. Each label is linked to its supporting source location. The codebook's
decision rules were applied during independent annotation and
reconciliation; the full codebook is in the replication package.

\para{Annotation and reliability.} The architecture was coded by hand
from the source at the pinned commit. Authors 1 and 2 independently annotated
a pilot block of 150 repositories using the shared codebook.
Disagreements were resolved through discussion between the two
annotators, followed by one codebook revision. The remaining 428
repositories were divided between them, with a random 10\% (43
repositories) independently annotated by both to assess consistency;
disagreements in this overlap were resolved using the same procedure. Four repositories whose
checkout was empty when labelled were later excluded, leaving the 574
with readable code. On the two annotators' independent labels, before
reconciliation, Cohen's $\kappa$ for the effective class was .85 in the
pilot and .74 in the main-block overlap; for whether frame and closure
differ, .94 in both (per-field tables in the replication package). The
pilot and main blocks do not differ in class mix (permutation $p=.81$) or
topology ($p=.76$), so we pool them. A static fact extractor recovers
mechanical facts such as interrupts (96\%) but only 43\% of classes
($\kappa=.24$), which is why the architecture is coded by hand.

Two further passes refine the labels. All 42 systems first labelled
\emph{custom} were re-read against a contrast sample (blind second coder
on 12, $\kappa=.84$), and 21 moved into named shapes by the codebook's own
rules. Every divergent system was re-read in a \emph{divergence pass} that
codes the mechanism hiding its agents; both annotators coded the 18
divergent pilot systems ($\kappa=.78$ [.55--1.00], above a pre-set gate of .70) and one
annotator the 88 in the main block.

\section{RQ1: How Are Agent Systems Built?}
\label{sec:rq1}

\subsection{Motivation}
Frameworks offer multi-agent coordination
designs~\cite{wu2024autogen,hong2024metagpt}, and benchmarks, failure
taxonomies and agent runtimes are increasingly built for multi-agent
systems~\cite{cemri2025mast,mei2025aios}, yet how many
deployed systems contain agents at all, and how they combine them, has not
been measured. It also matters \emph{where} agents sit: tools that read
only the top-level graph can see a system only if its agents appear there.

\subsection{Approach}
We label each system's class over the execution closure and over the
outer graph (Section~\ref{sec:design}), its topology and its interaction
flags. We relate topology and class to four behaviours (holding a
conversation, pausing for a human, running model-generated code, and MCP
use) with Cram\'er's $V$. For every system whose class or agent count
differs between frame and closure, a divergence pass codes the mechanism
that hides its agents and whether they run on every invocation. MCP and
agent-to-agent protocol use come from the static extractor.

\subsection{Results}
\begin{table}[t]
\centering
\footnotesize
\setlength{\tabcolsep}{3pt}
\begin{tabular}{@{}lrrl@{}}
\toprule
& $n$ & \% & 95\% CI \\
\midrule
\multicolumn{4}{@{}l}{\emph{Class, over the closure}} \\
workflow & 152 & 34.3 & [30.0--38.9] \\
single-agent & 146 & 33.0 & [28.7--37.5] \\
multi-agent & 93 & 21.0 & [17.5--25.0] \\
runtime-built roster & 52 & 11.7 & [9.1--15.1] \\
\midrule
\multicolumn{4}{@{}l}{\emph{Interaction}} \\
nested agent or subgraph & 137 & 30.9 & [26.8--35.4] \\
handoff between agents & 16 & 3.6 & [2.2--5.8] \\
MCP / agent-to-agent protocol & 186 / 16 & 42.0 / 3.6 & \\
\bottomrule
\end{tabular}
\caption{Architecture of the \analysisN{} analysed systems. Topologies are
in Table~\ref{tab:topo}.}
\label{tab:rq1}
\end{table}

\textbf{Two-thirds of LangGraph systems implement workflows or single-agent
architectures.} Of the \analysisN{} systems (Table~\ref{tab:rq1}), 34.3\% are
classified as workflows, in which LLM calls never choose the path, and
33.0\% as single-agent systems, together accounting for 67.3\% of the
corpus [62.8--71.5]. Only 21.0\% implement fixed-roster multi-agent
architectures, with a median of four agents (maximum 12), and a third of
these (30 of 93) have exactly two; 11.7\% construct their agent roster at
run time. Benchmarks and failure taxonomies focused on fixed-roster
multi-agent architectures thus represent only a subset of deployed
agentic systems, and would benefit from stratifying by the measured
rather than the claimed class.

\label{sec:rq1compose}

\begin{table}[t]
\centering
\footnotesize
\setlength{\tabcolsep}{4pt}
\begin{tabular}{@{}lrrrrr@{}}
\toprule
& & \multicolumn{4}{c}{\% of systems with} \\
\cmidrule(l){3-6}
& & multi-turn & human & model & \\
topology & $n$ & conv. & pause & code & MCP \\
\midrule
sequential & 147 & 35 & 7 & 10 & 30 \\
parallel & 25 & 16 & 12 & 4 & 36 \\
reflection & 24 & 38 & 8 & 12 & 21 \\
loop & 93 & 72 & 8 & 30 & 41 \\
router & 21 & 76 & 24 & 10 & 29 \\
supervisor & 21 & 71 & 24 & 38 & 43 \\
hierarchical & 42 & 79 & 43 & 64 & 67 \\
custom & 21 & 62 & 52 & 33 & 62 \\
none (roster) & 45 & 58 & 31 & 47 & 73 \\
\midrule
$V$ (topology) & & .38 & .35 & .40 & .29 \\
$V$ (class) & & .28 & .26 & .38 & .29 \\
\bottomrule
\end{tabular}
\caption{Capabilities by control-flow topology.}
\label{tab:topo}
\end{table}

\textbf{Multi-agent systems predominantly adopt centralized coordination
architectures.} Each class favours its own control shapes. Two
class--topology pairs cover 47.2\% of systems: a workflow wired as a fixed
sequence (122) and a single agent looping over its tools (87). Beyond
these, workflows fan out in parallel (20), single agents reflect with a
critic (24) or route once (14), and runtime rosters mostly have no fixed
shape (45 of 52). Of the 93 multi-agent systems, 42 are hierarchical and 21 supervisor-shaped, against 14
sequential, 7 router-shaped and 7 custom. Most of them (74.2\%) nest
subgraphs or in-node agents, 17.2\% hand control from one agent to
another, and a single system, a five-agent swarm, is peer-to-peer.

\textbf{Control-flow topology is more strongly associated with conversational
and human-interruption capabilities than agent multiplicity.} Table~\ref{tab:topo} relates shape to behaviour (human pauses are
extractor-detected interrupts; the orchestrator (3) and network (1)
shapes are omitted). Pipelines resemble batch jobs: sequential and
parallel graphs hold a conversation in 35\% and 16\% of cases and rarely
run model code (10\% and 4\%), and generator--critic reflection loops
converse in 38\%. Loops, routers, supervisors and hierarchies, in which a
model picks the next step for each request, converse in 71--79\%, and
hierarchies combine the most capabilities, running model-generated code
in 64\% of cases and pausing for a human in 43\%. For conversation and
human pauses, the topology separates systems more sharply than the
class ($V=.38$ vs.\ $.28$ and $.35$ vs.\ $.26$; every topology
association has Holm-adjusted $p\le.002$ over the four), whereas for model code
and MCP the two are comparable. Reporting the control shape (pipeline,
loop, hub, hierarchy) thus describes a system better than its agent count
alone.

\begin{figure}[t]
\centering
\includegraphics[width=\columnwidth]{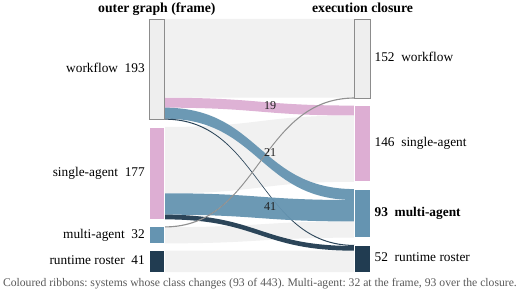}
\caption{Class over the outer graph (frame) against class over the
execution closure. Coloured ribbons are the 93 systems whose class
changes.}
\label{fig:flow}
\end{figure}

\textbf{Two-thirds of fixed-roster multi-agent systems cannot be identified as
such from their outer graph alone.}
The outer graph shows 32 multi-agent systems where the closure shows 93
(Figure~\ref{fig:flow}): 62 of the 93 (66.7\% [56.6--75.4]) are not
multi-agent at the outer graph. Overall, 93 systems (21.0\%) change class
between frame and closure, all but one towards more agents. We re-examined 88 main-block systems and confirmed divergence in 86. In
one case, the outer graph showed more agents than the execution closure.
Among the 85 systems with hidden agents, the hidden agents are mostly
deep-agent subagents behind a task tool (24 systems), agents built inside a
node (18), compiled agent graphs added as a node (12), separate graphs
invoked from a node (10) and agents behind an ordinary tool (7); 69.4\%
used prebuilt constructors. Hidden agents ran when selected by the model
in 65.9\% of systems, depending on the input in 17.6\%, and on every
invocation in 16.5\%. A test or trace with fixed
inputs may therefore never exercise them. Visualizers, static analyzers
and tracers that read only the compiled top-level graph would report a
workflow where a supervisor and its subagents run; following the
execution closure, and measuring test coverage over the agents a model
can reach, would avoid this blind spot.

\textbf{Tool-protocol integration is substantially more prevalent than
agent-to-agent protocol integration.}
42.0\% of systems integrate MCP, against 3.6\% for an
agent-to-agent protocol. MCP use increases with the class, from 28\% of
workflows and 38\% of single agents to 55\% of multi-agent systems and
73\% of runtime rosters ($V=.29$, $p<.001$). Of the 145 multi-agent or
runtime-roster systems, at most 14 (9.7\% [5.8--15.6]) call an agent
deployed elsewhere, an upper bound from a code scan that excludes
SDK clients.

\findings{(1)~\textbf{Most systems do not contain multiple agents}: 34\% are
fixed workflows, where code controls execution, and 33\% contain only one
agent. Another 21\% have multiple predefined agents, while 12\% create
their agents at runtime. (2)~Multi-agent systems mostly use centralized
coordination, and \textbf{the arrangement of agents is more closely
associated with system capabilities than the number of agents}.
(3)~\textbf{Two-thirds of fixed-roster multi-agent systems hide agents}
inside nodes, subgraphs, or tools, making them invisible in the outer
graph. (4)~Tool integration through MCP is common (42\%), but
\textbf{agent-to-agent protocol integration is rare} (3.6\%).}

\section{RQ2: Are Systems Described Accurately?}
\label{sec:rq2}

\subsection{Motivation}
READMEs are how users choose systems and how researchers sample them. If
``multi-agent'' in a README does not mean multi-agent in the code,
keyword-sampled studies and evaluations inherit the error. Checking
software's self-description against its behaviour has a long
line~\cite{gorla2014chabada,liesenfeld2024openwashing}, and README
content has been coded systematically~\cite{prana2019readme}, but not
for agent architecture.

\subsection{Approach}
To compare the measured class with how each system
describes itself, we coded each repository's \emph{claimed} architecture
(multi-agent, single-agent, agentic-unspecified, or no agent claim), its
scope (the system itself, or a framework, example or roadmap) and strength
(explicit or implied), from its name, GitHub description, topics and the
README at the pinned commit, blind to the measured class. Only
system-scoped claims enter the comparison: a template that lets users
``build multi-agent pipelines'' makes a capability claim, not a claim
about itself. Two human
annotators coded the claims with a shared codebook, in two rounds. On
the original 150 repositories, both independently coded a 15-repository
pilot to refine the codebook and then a 50-repository validation set
(class $\kappa=.97$, scope $\kappa=.93$, above a pre-set gate of .70);
Annotator~2 then coded the remaining 85. When the corpus was extended,
Annotator~2 coded the 429 added repositories, and Annotator~1 blindly
re-coded a random 30 of them ($\kappa=.80$ [.62--.95]). Annotator~2
recorded a confidence for each label, and both annotators jointly
reviewed the 137 labels below 0.7, 92 of them among the \analysisN{}
analysed systems. Claimed levels map to agent counts as none (no claim), one
(single-agent or unspecified) and two or more (multi-agent); measured
multi-agent and runtime-roster systems both count as two or more.
A system \emph{over-states} its architecture when it claims more agents
than measured and \emph{under-states} it when it claims fewer. We test the
gap under seven robustness variants and, exploratorily, over repository
creation date with a permutation trend test.

\subsection{Results}
\begin{figure}[t]
\centering
\includegraphics[width=\columnwidth]{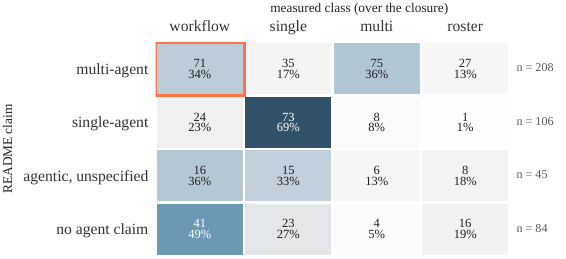}
\caption{README claim against measured class for the \analysisN{}
systems; percentages are of each row. The top three rows are the 359
system-scoped claimants. The outlined cell: 71 multi-agent claims describe
a fixed workflow.}
\label{fig:claims}
\end{figure}

\textbf{Four in five systems claim to implement agents, and nearly half claim
to be multi-agent.} Of the \analysisN{} systems, 208 claim
to be multi-agent, 106 single-agent and 45 agentic without saying how
many, while 84 make no system-scoped claim. The mix is similar across all
\harvestsize{} harvested repositories (262, 45.3\%, claim to be
multi-agent), so it does not result from our scoping.

\textbf{Two in five systems making architectural claims overstate their agent
multiplicity under our definition.} Of the 359 claimants (Figure~\ref{fig:claims}),
52.9\% are consistent, 40.7\% [35.7--45.8] over-state their architecture
and 6.4\% under-state it (exact binomial $p<10^{-22}$). A multi-agent claim
identifies four in five multi-agent systems (75 of 93) but is
correct in only 49.0\% of cases [42.3--55.8], describing a fixed
workflow almost as often as a multi-agent system (71 vs.\ 75).
Single-agent claims are correct in 68.9\% of cases [59.5--76.9] (Fisher's
exact $p=.0011$, Holm-adjusted $.0045$), and 111 of the 152 measured
workflows (73.0\%) claim to contain agents.

\textbf{The discrepancy between claimed and implemented architectures persists
across all seven robustness variants.}
the over-claim rate is 40.5\% for explicit claims only, 45.2\% with
runtime rosters excluded, 43.1\% with reviewed low-confidence labels excluded,
41.5\% on double-coded labels only, 35.0\% on double-coded or reviewed
labels ($n=117$), and 41.6\% and 40.4\% in the pilot and main blocks. It is also unlikely to be a marketing effect of popular projects, as
it does not vary with stars (44.8\%, 40.5\% and 36.2\% by thirds,
Holm-adjusted $p=1.00$), nor does the accuracy of multi-agent claims
(43\%, 51\%, 53\%). The over-claim rate also stays close under
alternative agent definitions: 43.2\% [38.2--48.3] when single LLM routers
count as workflows, and 37.6\% [32.7--42.7] when a producer and its
critic count as two agents.

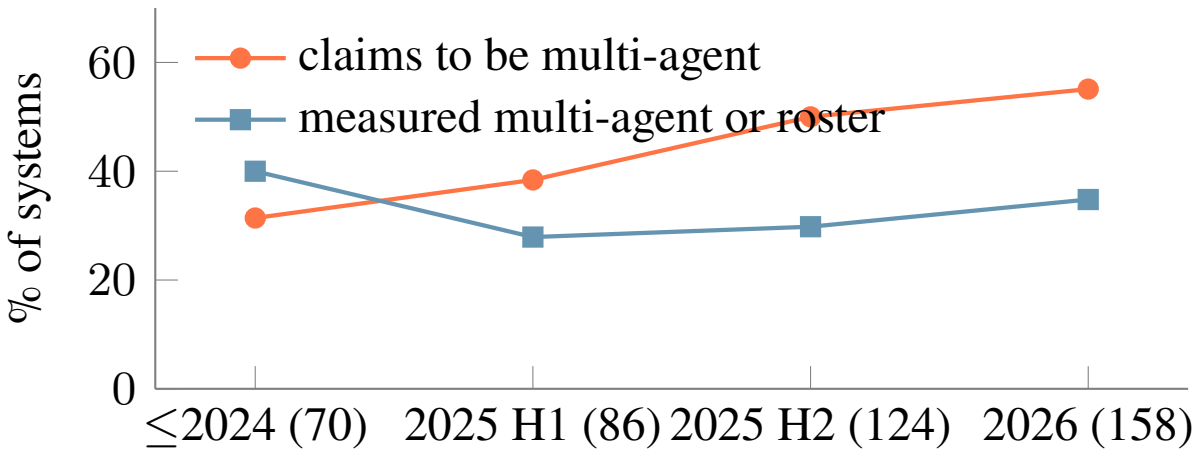
\begin{figure}[t]
\centering
\begin{tikzpicture}
\begin{axis}[
  width=\columnwidth, height=4.1cm,
  ymin=0, ymax=70, ytick={0,20,40,60},
  ylabel={\% of systems}, ylabel style={font=\footnotesize},
  symbolic x coords={2024,2025a,2025b,2026},
  xtick=data,
  xticklabels={{$\le$2024 (70)},{2025 H1 (86)},{2025 H2 (124)},{2026 (158)}},
  tick label style={font=\footnotesize},
  enlarge x limits=0.12,
  axis lines*=left, axis line style={gray},
  legend style={font=\footnotesize, draw=none, fill=none, at={(0.02,0.98)}, anchor=north west},
  legend cell align=left,
  every axis plot/.append style={thick, mark size=1.6pt},
]
\addplot[color=accent, mark=*] coordinates {
  (2024,31.4) (2025a,38.4) (2025b,50.0) (2026,55.1) };
\addlegendentry{claims to be multi-agent}
\addplot[color=steel, mark=square*] coordinates {
  (2024,40.0) (2025a,27.9) (2025b,29.8) (2026,34.8) };
\addlegendentry{measured multi-agent or roster}
\end{axis}
\end{tikzpicture}
\caption{Share of systems that claim to be multi-agent against the share
measured with two or more agents, by repository creation date ($n$ per
period in brackets; 5 systems have no creation date).}
\label{fig:trend}
\end{figure}

\textbf{Multi-agent claims are increasingly prevalent across newer repository
cohorts, without a corresponding statistically significant increase in
measured multi-agent architectures.} By repository creation date, the share of systems
claiming to be multi-agent rose from 31.4\% of those created by 2024 to
38.4\% in the first half of 2025, 50.0\% in the second half and 55.1\% in
2026 (Figure~\ref{fig:trend}; permutation trend test $p<.001$, $n=438$),
whereas the share measured with two or more agents did not rise
(40.0\%, 27.9\%, 29.8\%, 34.8\%; $p=.14$). The over-claim rate rose
with the claims, from 26.5\% to 43.9\% of claimants, although this rise
alone does not survive correction across the time comparisons we
explored. The analysis is exploratory, since creation date is not the
date of the pinned commit.

\textbf{Architectural discrepancies appear to reflect different
interpretations of what constitutes an agent.} In the over-claiming
READMEs, ``agent'' mostly names a role-prompted LLM step (a
``Researcher Agent,'' a ``Writer Agent'') rather than a unit that decides
what runs next: the community uses the word for what a step \emph{does},
whereas the control-based definition, shared by framework vendors, uses
it for what a step \emph{decides}. A study that selects ``multi-agent''
repositories by README keyword would therefore start from a population
that is about half workflows and single agents, and mining studies should
validate the class against the code before drawing conclusions about
multi-agent behaviour.

\findings{(1)~\textbf{Most systems describe themselves as agent-based} (81\%),
and nearly half claim to be multi-agent (47\%). (2)~Of the systems making
architectural claims, \textbf{41\% claim more agents than their code
implements}. Only 49\% of multi-agent claims are correct; 71 of the 208
systems making such claims are actually fixed workflows. (3)~\textbf{The
mismatch remains across all seven robustness analyses} and does not
significantly vary with repository popularity. (4)~\textbf{Multi-agent
claims have become more common in newer repositories}, but the measured
prevalence of multi-agent architectures has not increased significantly.}

\section{RQ3: How Are Agent Systems Shipped, and What Do Agents Change?}
\label{sec:rq3}

\subsection{Motivation}
Developers report deployment as a leading pain point of agent
frameworks~\cite{agentchallenges2025}. Two visions of multi-agent deployment coexist. In one, agents are
independent services: the A2A protocol describes ``independent,
potentially opaque AI agent systems''~\cite{a2aspec}, LangGraph proposes
embedding remotely deployed graphs as subgraphs~\cite{lsremotegraph}, and
Kubernetes-native runtimes give each agent its own
Pod~\cite{cncfkagent}. In the other, agents are modules of one
application behind a central API~\cite{azuremultiagent}. Which vision practice follows, and whether adding
agents changes the deployment, decides what agent runtimes, protocols and
operations tooling should support.

\subsection{Approach}
A static extractor records 91 facts per repository from deployment
descriptors and source (substrate, services and their roles, replicas,
restart policy, probes, volumes, limits, user, base image), each with
file and line; annotators code the deployment unit and how graphs map
to containers, and a replica pass ($n=136$ stateful systems, pilot
$\kappa=.83$) decides whether containers started from one image
are replicas or one image in several roles. We relate class to 21 deployment and content
fields with permutation tests, Holm-corrected over 21
(Table~\ref{tab:inside}), and report bias-corrected Cram\'er's $V$ with
bootstrap intervals where we claim no difference.

\subsection{Results}
\begin{figure}[t]
\centering
\includegraphics[width=\columnwidth]{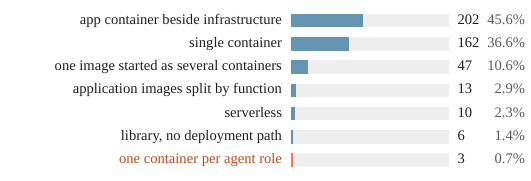}
\caption{Deployment unit of the \analysisN{} systems (one value per
system). Only three give an agent role its own container.}
\label{fig:pack}
\vspace{-0.3cm}
\end{figure}

\textbf{Agentic systems predominantly use conventional Python container
images.} Of the
\analysisN{} systems, 434 (98.0\%) ship a Dockerfile; two in three
(67.3\%) start from the official Python image, 83.7\% use a slim variant
and 44.5\% a multi-stage build. Base images are pinned by tag in 82.6\% of
systems, left at \texttt{:latest} or untagged in 14.4\%, and pinned by
digest in one, and 5.0\% copy a secret into the image. Nearly half
(44.9\%) ship two or more Dockerfiles, most often for a separate frontend
image (27.1\%). These figures come from the extractor and were not
validated by hand.

\textbf{Nearly nine in ten systems package the entire graph within a single
application container.} The whole graph runs in one container in 88.9\%
of systems. By deployment unit (Figure~\ref{fig:pack}), 45.6\% run one
application container beside infrastructure containers such as a
database and 36.6\% a single container, together 82.2\%; a further
10.6\% start one image as several containers.

\textbf{Logical agent boundaries rarely correspond to independent deployment
boundaries.} Only three of the \analysisN{}
systems give an agent role its own container, two of them cloud-vendor
samples, and service boundaries follow agent roles in one of the 93
multi-agent systems. Systems with several application containers
partition them by software function instead: 37 start one image as API,
worker and scheduler, and 13 ship a separate image per function. Few
systems scale out: only 21 (4.7\% [3.1--7.1]) are multi-instance, 12 by
replication and 9 by spawning containers at run time. Practice thus
largely follows the second vision, in which agents are modules rather
than services, and the platform restarts, replaces and scales the
whole application, not each agent.

\textbf{Agentic systems are provisioned similarly to conventional web
applications.} Two
in three systems deploy with Compose (68.6\%) and 8.1\% ship Kubernetes
manifests; 72.0\% serve the graph from their own FastAPI server, and only
5.6\% run on LangGraph's Agent Server, although 16.9\% ship its
configuration file. Half set a restart policy (51.9\%) or a health check
or probe (54.9\%), few set resource limits (15.1\%), 70.7\% run as
root, and 63.0\% ship no observability.

\begin{table}[t]
\centering
\footnotesize
\setlength{\tabcolsep}{3pt}
\begin{adjustbox}{width=\columnwidth}
\begin{tabular}{@{}lrrrrrc@{}}
\toprule
& & \multicolumn{4}{c}{by class} & \\
\cmidrule(lr){3-6}
& & work- & single- & multi- & runtime & Cram\'er's \\
& All & flow & agent & agent & roster & $V$ \\
$n$ & 443 & 152 & 146 & 93 & 52 & \\
\midrule
\multicolumn{7}{@{}l}{\emph{No difference by class}} \\
2+ app images & 66.6 & 61 & 66 & 71 & 79 & .09 \\
database or cache & 37.7 & 40 & 31 & 37 & 52 & .10 \\
health check/probe & 54.9 & 51 & 51 & 59 & 69 & .09 \\
runs as root & 70.7 & 78 & 67 & 67 & 65 & .09 \\
resource limits & 15.1 & 15 & 10 & 18 & 25 & .11 \\
observability & 37.0 & 35 & 38 & 32 & 48 & .05 \\
\midrule
\multicolumn{7}{@{}l}{\emph{Differs by class}} \\
model-generated code & 25.1 & 6 & 23 & 45 & 50 & .38$^\ast$ \\
\quad unisolated & 17.6 & 5 & 18 & 31 & 31 & .27$^\ast$ \\
MCP subprocesses & 22.3 & 14 & 21 & 26 & 46 & .22$^\ast$ \\
human pause & 13.1 & 9 & 7 & 22 & 27 & .20$^\ast$ \\
queue worker & 19.6 & 16 & 14 & 19 & 46 & .23$^\ast$ \\
long-term store & 13.5 & 8 & 12 & 24 & 17 & .15$^\ast$ \\
\bottomrule
\end{tabular}
\end{adjustbox}
\caption{Deployment features by architecture class (\% of systems).
$^\ast$~Holm $p<.05$.}
\label{tab:inside}
\vspace{-0.3cm}
\end{table}

\textbf{Deployment configurations exhibit limited variation across agent
architecture classes.} The class shows almost no association with
packaging ($V=.04$, $p=.28$), and hidden agents ship in
the same application image as everything else (93.2\% of divergent
systems vs.\ 92.4\% of the rest). The number of application images
(median two in every class; agents against images $\rho=.10$), the store,
the probes, the privileges and the observability all differ by
$V\le.11$, none significantly after Holm correction, with every bootstrap
upper limit below .25. Only recovery and provisioning settings vary:
runtime-roster systems set a restart policy more often (73\% vs.\
40--56\%, $V=.18$, Holm $p=.006$), and declared volumes, CI image builds
and multi-instance deployment differ weakly ($V\le.16$).

\textbf{Multi-agent systems support model-generated code execution
substantially more frequently than workflows.}
Multi-agent and runtime-roster systems run model-generated code
seven to eight times as often as workflows (45\% and 50\% vs.\ 6\%;
$V=.38$, bootstrap interval [.31, .47]), host MCP tool servers as
subprocesses up to three times as often ($V=.22$), and more often add
human pauses and queue workers ($V=.20$ and $.23$). They also keep more
memory beyond a single conversation, with a long-term store in 24\% of
multi-agent systems against 8\% of workflows ($V=.15$), whereas
dedicated agent memory libraries remain rare in every class (23 systems,
5.2\%, 20 of them using mem0).

\textbf{Three-quarters of systems supporting unisolated model-generated code
execution are configured to run as root.} Of the 111 systems that
run model-generated code, only 27 send it to a sandboxed service and 6 to
an external execution API, while 50 run it as a subprocess in the agent's
container and 28 in the agent's process (the \emph{unisolated} row of
Table~\ref{tab:inside}, a lower bound). Of these 78, 59 (75.6\%
[65.1--83.8]) run as root, 55 as root without resource limits. Thirteen
also give the container access to the host: two mount the Docker socket,
which lets the container control the host; five run privileged or with
added capabilities; and six mount broad host directories, giving read and
write access to host files. More broadly, 143 systems (32.3\%
[28.1--36.8]) run model-generated code without isolation or MCP tool
servers as subprocesses of the agent container; 71.3\% of them run as
root and 80.4\% set no resource limits. Unisolated model code
becomes more frequent with more agents (workflows 5\%, multi-agent 31\%),
while root execution and missing limits do not. A model that is
prompt-injected into a destructive command would act with the
container's full privileges, and in the systems that mount the Docker
socket with control of the host.
Frameworks and templates that make it easy to add a code-executing agent
could make sandboxing, a non-root user and resource limits the default.

\findings{(1)~\textbf{Agents are usually deployed together, not as separate
services}: 82\% of systems use a single application container, either
alone or alongside infrastructure services. Only three of 443 systems
assign an agent role its own container. (2)~\textbf{Systems with more agents
do not have substantially different container configurations}, resource
limits, or monitoring practices. (3)~\textbf{They do support different
capabilities}: 45\% of fixed-roster multi-agent systems execute
model-generated code, compared with 6\% of workflows. (4)~\textbf{Security
protections are often missing}: 32\% of systems run model-generated code
without isolation or launch MCP tools as local subprocesses, and most of
these systems run as root.}

\section{Threats to Validity}
\label{sec:threats}

\para{Construct.} Our classification relies on a control-based definition
of an agent; alternative definitions based on prompted roles or LLM calls
could yield different architectures. Topology is the least reliable label
(main-block $\kappa=.68$), particularly at the boundary between a
coordinating agent and a dispatching step. For RQ2, we map agentic claims
that do not specify multiplicity to the one-agent level, although these
claims do not explicitly state an agent count; likewise, the codebook
records any use of ``agent'' as a singular noun naming the system as a
single-agent claim, which need not be a deliberate statement about
multiplicity.

\para{Internal.} Architecture labels were independently coded in the pilot and the 10\% main-block overlap. One annotator coded each remaining repository and most divergence cases. We report agreement before reconciliation. Annotators may have consulted LLMs during coding, potentially introducing shared biases. Both annotators independently coded README claims in the pilot and validation sets, followed by a blind re-check of 30 repositories and joint review of low-confidence labels. High-confidence errors may remain undetected. Several deployment and capability indicators come from static extraction and may miss runtime behaviour. Our estimate of unisolated model-code execution is a lower bound, while that of remotely deployed agents is an upper bound. Temporal trends use repository creation dates, and some repositories may be copies of the same project.

\para{External.} Our corpus is limited to public Python-based LangGraph
repositories with at least six stars and deployment artifacts. The systems
are relatively young (median age 2.7 months), and our analysis captures
shipped configurations rather than observed production deployments.
Findings may therefore not generalize to private, less popular, or other
agent-framework systems.

\section{Conclusion}
\label{sec:conclusion}
We empirically studied 443 open-source LangGraph systems to
understand how agents are implemented, described, and deployed. Our
findings challenge common assumptions about multi-agent software: most
systems are workflows or single-agent applications, architectural claims
frequently overstate the number of agents, and multiple agents are
typically packaged within the same application container. Moreover,
agents are often hidden beyond the outer graph, while multi-agent
architectures are associated with greater use of model-generated code,
frequently without isolation.

These results provide an empirical foundation for researchers to develop
more representative agent benchmarks and datasets, practitioners to
evaluate agent architectures beyond repository claims, and tool developers
to improve architecture analysis and deployment support. More broadly, our
study highlights the importance of examining source-level execution
control and deployment configurations to understand how agentic systems
are built and shipped in practice.

\bibliography{references}

\end{document}